\documentclass[a4paper,11pt]{article}

\pdfoutput=1 % if your are submitting a pdflatex (i.e. if you have
\usepackage{jheppub_modified} % for details on the use of the package, please
\usepackage[T1]{fontenc} % if needed

\usepackage{verbatim}
\usepackage{color}
\usepackage{graphicx}
\usepackage{subcaption}

\usepackage{sectsty}
\allsectionsfont{\boldmath}

\usepackage{bigcenter}

\usepackage{xspace}
\usepackage[dvipsnames,table]{xcolor}
\usepackage{tabularx}
\usepackage[normalem]{ulem}
\newcolumntype{C}[1]{>{\centering\arraybackslash}p{#1}}

\newcommand{\bib}[1]{Ref.~\cite{#1}}

\newcommand{\tab}[1]{Table~\ref{#1}}

\newcommand{\sect}[1]{Section~\ref{#1}}

\newcommand{\appen}[1]{Appendix~\ref{#1}}

\newcommand{\bea}{\begin{eqnarray}}
\newcommand{\eea}{\end{eqnarray}}

\newcommand{\vbfnlo}{\textsc{VBFNLO}}
\newcommand{\bases}{\textsc{BASES}}
\newcommand{\mulbos}{\textsc{MulBos}}
\newcommand{\formcalc}{\textsc{FormCalc}}
\newcommand{\feynarts}{\textsc{FeynArts}}
\newcommand{\madgraph}{\textsc{MadGraph}}
\newcommand{\sherpa}{\textsc{Sherpa}}
\newcommand{\mocanlo}{\textsc{MoCaNLO}}
\newcommand{\loopints}{\textsc{LoopInts}}
\newcommand{\looptools}{\textsc{LoopTools}}
\newcommand{\lhapdf}{\textsc{LHAPDF}}

\title{MulBos: A Monte Carlo program for polarized multiboson production processes at the LHC}

\author[1]{Thi Nhung Dao,}
\author[1,2,3]{Trung Tin Huynh,}
\author[1]{Duc Ninh Le,}
\author[1]{Van Cuong Le}

\affiliation[1]{Phenikaa Institute for Advanced Study, Phenikaa University, Hanoi 12116, Vietnam}
\affiliation[2]{Department of Theoretical Physics, Faculty of Physics and Engineering Physics, University of Science, Ho Chi
Minh City, Vietnam}
\affiliation[3]{Vietnam National University, Ho Chi Minh City, Vietnam}

\emailAdd{nhung.daothi@phenikaa-uni.edu.vn}
\emailAdd{trungtin907@gmail.com}
\emailAdd{ninh.leduc@phenikaa-uni.edu.vn}
\emailAdd{cuong.levan@phenikaa-uni.edu.vn}

\abstract{MulBos (for MultiBoson production) is a parton-level program to calculate polarized cross sections 
  for $W^+W^-$, $W^\pm Z$, and $ZZ$ production processes with fully leptonic decays at the LHC. 
  The calculations are performed at next-to-leading order (NLO) QCD+EW accuracy. 
  In this release paper, we describe important features of the program and give instructions for installation and usage. 
  Important practical details are also provided. The source code is publicly available.}

\begin{document}
 \maketitle
\flushbottom

\section{Introduction}
\label{sec:intro}
Measuring polarized cross sections of massive diboson production processes at the Large Hadron Collider (LHC) is an important ongoing project of 
the particle physics community. By now, ATLAS has succeeded in measuring doubly polarized cross sections for $WZ$ \cite{ATLAS:2022oge,ATLAS:2024qbd}, $ZZ$ \cite{ATLAS:2026fhf}, and same-sign $W^\pm W^\pm jj$ \cite{ATLAS:2025wuw}. CMS has published results for the same-sign $W^\pm W^\pm jj$ \cite{CMS:2020etf}. The $W^+W^-$ measurements are more challenging due to the top quark contributions, 
which need to be properly subtracted. Although significant progress has been made, improved precision is still needed for all polarization combinations, to test the Standard Model (SM) predictions more stringently and enhance sensitivity to new physics.  

On the theoretical side, considerable efforts have been devoted to obtaining more precise predictions for polarized cross sections. 
For inclusive diboson production with fully leptonic decays, fixed order calculations have reached the level of next-to-next-to-leading order (NNLO) QCD in \cite{Poncelet:2021jmj,Carrivale:2025mjy,Pelliccioli:2025com} (see \cite{Denner:2020bcz,Denner:2020eck,Denner:2021csi} for the earlier next-to-leading order (NLO) QCD calculations)
and NLO electroweak (EW) in \cite{Denner:2021csi,Le:2022lrp,Le:2022ppa,Denner:2023ehn,Dao:2023kwc,Dao:2024ffg}. 
Furthermore, extension to the case of semileptonic decays has been done in \cite{Denner:2022riz} for inclusive diboson processes at NLO QCD.

For EW $VVjj$ production with fully leptonic decays, results at the level of NLO EW have been published in \cite{Denner:2024tlu,Denner:2025xdz,Denner:2026vmf}, using 
the same calculation method developed for the inclusive diboson processes. 
Earlier leading-order (LO) studies of these processes are available in \cite{Ballestrero:2017bxn,Ballestrero:2019qoy,Ballestrero:2020qgv}. 
The first study of triply polarized cross sections has been recently published 
in \cite{Le:2026oux} for the case of $WWW$ production with fully leptonic decays at LO.

Beyond fixed-order calculations, good progress on parton showers (PS) and event generation has also been made. Exact NLO QCD matched to PS using the 
Powheg-Box framework has been achieved in \cite{Pelliccioli:2023zpd} for the inclusive $VV$ case. 
\sherpa\ \cite{Hoppe:2023uux,Hoppe:2026fge} can generate events for polarized multi-boson production at an approximate NLO QCD matched to PS. 
Alternatively, matching to PS at LO (tree-level or loop-induced processes \cite{Javurkova:2024bwa}) can be performed with \madgraph\ \cite{BuarqueFranzosi:2019boy}.

The next target is matching the fixed-order NLO EW matrix elements to QED PS. To promote and facilitate this effort, the 
NLO EW matrix elements should be made fully available to the public. This is one of the purposes of the present work, where the 
full source code of our Monte Carlo (MC) program including all matrix elements at NLO QCD+EW for all diboson processes is made publicly available to the community. 
The name of the program is \mulbos, an acronym for multiboson production. In this first release, only diboson processes are included. 
Similar results for triboson processes are planned for the next release. The name \mulbos\ is chosen with this in mind.

An important feature of our program is that 
all matrix elements are implemented using the Pole Approximation (PA) \cite{Aeppli:1993cb,Aeppli:1993rs,Denner:2000bj,Ballestrero:2017bxn}, 
with an appropriate on-shell projection procedure \cite{Denner:2000bj,Denner:2021csi,Denner:2024xul,Le:2026oux},
thereby making the computation of polarized cross sections possible. The PA is commonly known as the Double Pole Approximation (DPA) when 
applying to two-resonance processes. 
Very recently, a new computer program \mocanlo\ \cite{Denner:2026phn}, which is also capable of calculating polarized $VV$ cross sections 
at NLO QCD+EW, has been published. The matrix elements of \mocanlo\ are also calculated using the PA. 
Although \mocanlo\ and \mulbos\ perform similar calculations, they use different computational tools, such as loop integral 
libraries, MC integrators, etc, enabling independent crosschecks for the predictions. 

Alternatively, methods based on the Narrow Width Approximation (NWA) \cite{Richardson:2001df,Uhlemann:2008pm,Artoisenet:2012st} are employed in \sherpa\ and \madgraph. 
Both PA and NWA are on-shell approximations. There are however differences in the implementation of spin correlations between the production amplitudes 
and the decay amplitudes, as well as in the off-shell smearing of the resonance propagators.  

The numerical results of \mulbos\ at NLO QCD+EW have been published for $W^\pm Z$ \cite{Le:2022lrp,Le:2022ppa}, $W^+W^-$ \cite{Dao:2023kwc,Dao:2024ffg}, and $ZZ$ \cite{Carrivale:2025mjy,Le:2026vnn}. 
Notably, the program can calculate the on-shell $tW$ contribution to the polarized $W^+W^-$ cross sections. This allows for a proper subtraction of the $tW$ contribution, which is 
needed in the measurement of the polarized $W^+W^-$ cross sections. The first study of this $tW$ subtraction has been made in \cite{Dao:2024ffg} using an ATLAS cut setup. 
With the release of the code, experimentalists and theorists are now able to obtain numerical results for other kinematic cut setups.  

In the following, important information about the source code and instructions to install and run the program will be provided in 
\sect{sec:install}, \sect{sec:layout}, and \sect{sec:license}.
Guidelines to calculate NLO QCD+EW cross sections are given in \sect{sec:cal_pol_xs}. 
We then conclude in \sect{sec:conclusion}. 
The list of all processes and contributions is provided in \appen{sec:list_proc_cont}. 
Further information of all contributions is given in \appen{sec:cont_details}. 
%%%
\section{Installation and run}
\label{sec:install}
The source code of \mulbos\ is fully available and can be downloaded at
\begin{center}
\url{https://github.com/mulbos/mulbos}
\end{center}
%===================================================================
\subsection{Prerequisites}
\label{sec:pre}
The basic installation requires GNU {\tt make}, the Intel {\sc Fortran} compiler {\tt ifx}. 
The loop integral library, \loopints, additionally needs a C compiler and has been tested
with {\tt gcc}.
\lhapdf\ (version $\ge$ 6.2.3 is recommended) \cite{Buckley:2014ana} should be installed by the user to provide parton distribution functions (PDFs).

The current version of \mulbos\ cannot be compiled with {\tt gfortran} due to a specific implementation 
of \loopints. The Intel Fortran compiler {\tt ifx} is therefore required. 
It is free of charge and can be easily installed from APT or YUM repositories. Detailed instructions 
for this installation are given in the \mulbos\ manual. 

For easy compilation, job submission, and result analysis, simple python scripts are provided. 
To run these scripts, python 3 is additionally required. It is possible to compile all the libraries, launch calculations, and 
combine results without using python. In that case, similar scripts (using Bash or another language) should be prepared as 
a large number of contributions need to be separately calculated at NLO QCD+EW for every diboson process. 
%%%
%===================================================================
\subsection{Compilation and run}
\label{sec:compile}
Upon downloading \mulbos, one goes to the home directory of the program. 
From here, the compilation can be done with one command: 
\begin{verbatim}
python3 setup.py
\end{verbatim}
This command installs all supporting libraries including {\tt FormCalc\_tools}, {\tt basesv5.1}, \\
{\tt LoopInts}, {\tt utilities}. Note that the amplitudes are not compiled at this step.

To perform a calculation for a specific process, say $ZZ$, one first creates a personal working directory 
named e.g. {\tt my\_working}. This directory can be placed anywhere. A good place is the \mulbos\ home directory.
One then copies the template folder {\tt run\_templates/ZZ}, containing the run script {\tt run\_ZZ.py} 
and the input card files in the folder {\tt cards}, to this working directory. 

From now on, the user works exclusively in the {\tt my\_working} directory. Leave the template files in the 
directory {\tt run\_templates} untouched. 
Go to the folder {\tt my\_working/ZZ} and edit the file {\tt run\_ZZ.py} to
provide the path to \mulbos\ home directory (search {\tt home\_mulbos}) 
and the path to LHAPDF installation directory. 

The user then executes the following commands from the {\tt my\_working/ZZ} directory:
\begin{verbatim}
python3 run_ZZ.py
\end{verbatim}
This will compile the relevant $ZZ$ amplitude directories, 
process the input parameter file {\tt cards/input.dat.in} and cut parameter file {\tt cards/cuts.dat.in}, 
launch jobs, and write all results into a new directory named 
{\tt results\_ZZ}. This directory contains results of various contributions (e.g. LO, virtual corrections, real corrections) to 
a particular polarization. The user then combines these contributions via the following command from the \mulbos\ home directory:
\begin{verbatim}
python3 analysis_box/analyze_results.py --dir path/to/results_ZZ/
\end{verbatim}
to obtain the final results. More detailed instructions are provided in the manual.
%%%
%===================================================================
\subsection{Input files and parameters}
\label{sec:input} 
\mulbos\ reads in input parameters through the following input files:
\begin{itemize}
\item {\tt run\_VV.py}: Important run parameters.
\item {\tt input.dat.in}: Run and model parameters.
\item {\tt cuts.dat.in}: Kinematic cut parameters.
\end{itemize}
%%%
\subsection{Checks, bug reports, comments}
Extensive checks for all components have been done by consistency checks (e.g. UV, IR finiteness, independent implementations) 
as well as comparing with external programs (\vbfnlo\ \cite{Baglio:2024gyp}, \sherpa\ \cite{Hoppe:2023uux}, \mocanlo\ \cite{Denner:2026phn}). 

Nevertheless, we cannot be sure that the program is free of bugs. 
If you encounter any problems or detect anomalous results, please inform us via {\tt leducninh@gmail.com} 
or open an issue at github: \url{https://github.com/mulbos/mulbos/issues}. 

Comments and suggestions are most welcome. Please let us know if you have any ideas how to improve the program.
%%%
\section{Source and directory layout}
\label{sec:layout}
The \mulbos\ source tree contains the following subdirectories:
\begin{itemize}
\item {\tt driver/:} Containing the main program {\tt main.F} and a makefile template {\tt makefile.in} 
which is used to create the final makefile.
\item {\tt tools/:}
\begin{itemize}
\item {\tt utilities/:} Containing routines for calculating model parameters, run 
parameters, 
generating momenta of external-state particles, 
on-shell mappings, kinematic cuts, PDFs, filling histograms of kinematic distributions, 
the integrands of various contributions (LO, virtual corrections, real-emission corrections, ...). 
The Catani-Seymour-Dittmaier dipole subtraction method \cite{Catani:1996vz,Dittmaier:1999mb,Catani:2002hc} is here implemented. 
Renormalization constants for virtual corrections are here included. 
Routines to read in input files and print out important information are placed here as well.
\item {\tt FormCalc\_Tools/:} These interface files are needed for the calculation of the \formcalc\ matrix 
elements in the {\tt processes} directory. They have been adapted from \formcalc-6.0 \cite{Hahn:1998yk, Hahn:2006qw}. 
In more details, the purpose of these routines are to calculate spinors, polarization vectors for each external-state 
particle, and some basic functions of these quantities. 
\item {\tt integrators/:} Containing the MC integrator {\tt BASES-5.1} \cite{Kawabata:1985yt,Kawabata:1995th}, 
which is needed for the phase-space integration and kinematic distribution generation. 
\item {\tt loops/:} Containing the self-developed library \loopints, for the calculation of 
one-loop integrals needed for the virtual corrections or loop-induced processes. 
A stand-alone version of \loopints\ will be published elsewhere.
\end{itemize}
%%%
\item {\tt processes/:} Routines to calculate helicity amplitudes for the processes
provided. The production and decay helicity 
amplitudes are generated by \formcalc\ + \feynarts\ \cite{Kublbeck:1990xc, 
Hahn:1998yk, Hahn:2000kx, Hahn:2006qw}. 
Additional work is needed to combine these amplitudes according to the PA 
to obtain multi-gauge boson polarized amplitudes, as described in \cite{Le:2022ppa,Dao:2023kwc,Dao:2024ffg}. 
\formcalc-6.0 and \feynarts-3.4 have been used to generate all amplitudes for the diboson processes. 
Importantly, the list of processes, contributions and their IDs are provided in the {\tt processes\_list.py} file 
located in this folder.
\item {\tt run\_templates/:} Run templates for all processes.
\item {\tt analysis\_box/:} Python scripts for combining results and data analysis. 
\item {\tt manual/:} The Latex source files of the manual.
\end{itemize} 

%===================================================================
\section{License and credits}
\label{sec:license}
The GNU General Public License~(GPL) version~3 is adopted as the license of \mulbos. 
The source code is fully available to users. 
They also have the freedom to modify the program, keeping in mind that 
they must be responsible for the changes they implemented. 
Guidelines for redistribution and other details are provided 
in the {\tt COPYING} file shipped together with the source code. 
%%%

\mulbos\ contains codes taken and adapted from other open-source programs.
The matrix elements are based on automatically
generated code from {\sc FeynArts+FormCalc}~\cite{Kublbeck:1990xc, 
Hahn:1998yk, Hahn:2000kx, Hahn:2006qw}. 
Some main interface routines for process and input-parameter initialization are adapted 
from {\sc FormCalc-6.0} codes. 
The phase space generation codes, which generate off-shell momenta from random numbers, 
are based on codes taken from \vbfnlo\ \cite{Arnold:2008rz,Baglio:2014uba,Baglio:2024gyp}. 
The routines which read in input parameter values from the card files are 
also taken from \vbfnlo.

A very slightly modified version of the \bases-5.1 \cite{Kawabata:1985yt,Kawabata:1995th} library is shipped 
together with the code. This is needed for Monte-Carlo integration and the generation of kinematic distributions. 

One-loop integrals are calculated by the library \loopints. Here, some codes are 
taken and adapted from \looptools\ \cite{Hahn:1998yk}. Specifically, they include the cache system (see {\tt cache.c}), 
Passarino-Veltman reduction for 3-point and 4-point tensor integrals. The routines to solve the system 
of linear equations needed by this reduction method are also taken from \looptools, see {\tt solve-LU.F}. 
The core parts of \loopints, including 2-point integrals, 3-point and 4-point scalar integrals have been implemented by us from scratch. 
This library has been cross checked and used in many calculations \cite{Nhung:2009pm,Boudjema:2009pw,Nhung:2013jta,Campanario:2013qba,Baglio:2018rcu,Dao:2024ffg}.
%%%
\section{Calculating polarized cross sections and distributions}
\label{sec:cal_pol_xs}
%%%
Here we give brief instructions to calculate polarized cross sections and distributions at NLO QCD+EW. 
More details are provided in the manual. 
The list of Polarization ID numbers, denoted as IDh (h for helicity), are provided in \tab{tab:IDs_polars}. 
The list of Process ID (IDp) and contribution ID (IDc) numbers are provided in 
\tab{tab:IDs_proc_cont_WpZ} for $W^+Z$; 
\tab{tab:IDs_proc_cont_WmZ} for $W^-Z$;
Tables~\ref{tab:IDs_proc_cont_WW_U},\ref{tab:IDs_proc_cont_WW_D},\ref{tab:IDs_proc_cont_WW_gg_aa}, 
\ref{tab:IDs_proc_cont_WW_B} for $W^+W^-$;
Tables~\ref{tab:IDs_proc_cont_ZZ_U},\ref{tab:IDs_proc_cont_ZZ_D},\ref{tab:IDs_proc_cont_ZZ_gg_aa}, 
\ref{tab:IDs_proc_cont_ZZ_B} for $ZZ$. 
\mulbos\ can calculate directly all polarized cross sections specified in \tab{tab:IDs_polars} for each 
individual contribution.  
%%%
\begin{table}[th!]
\begin{center}
%\footnotesize
%\setlength\tabcolsep{0.03cm}
%\fontsize{7.0}{7.0}
\begin{tabular}{|cc|cc|cc|cc|cc|}\hline
IDh  & Name & IDh & Name & IDh & Name & IDh & Name & IDh & Name \\
\hline
44 & UU & 22 & LL & 25 & LT & 41 & UM & 34 & PU \\
52 & TL & 55 & TT & 24 & LU & 43 & UP & -44 & Int \\
42 & UL & 54 & TU & 45 & UT & 14 & MU & $\lambda_1\lambda_2$ &  \\
\hline
\end{tabular}
%%%
\caption{\small Polarization ID (IDh) numbers and names for the $V_1V_2$ processes. Longitudinal polarization 
is denoted by the letter L or number $2$, transverse polarization T or $5$, unpolarized case U or $4$, 
transverse left polarization M or $1$, transverse right polarization P or $3$. 
The first character is for the first gauge boson $V_1$, the second character for $V_2$. 
The interference term, defined as the difference between the unpolarized cross section (UU) and the polarization 
sum of the TT, TL, LT, and LL, has IDh $=$ $-44$.
The last IDh denoted as $\lambda_1\lambda_2$ with $\lambda_i = 1,2,3$ is for other possibilities such as $12$, $13$, etc.}
\label{tab:IDs_polars}
\end{center}
\end{table}
%%%
\subsection{$W^\pm Z$}
\label{sec:cal_xs_WZ}
We first take the $W^+Z$ process (IDp = 1) in \tab{tab:IDs_proc_cont_WpZ}.
In order to obtain results at NLO QCD+EW one has to sum over all contributions with IDc from 1 to 17. 
Note that the special case of IDc = 0 is reserved for the unpolarized off-shell LO contribution. 
This is not needed for calculating polarized cross sections. It is however useful for crosschecking with other programs.   

Using the provided python script {\tt run\_WZ.py} in {\tt run\_templates}, one calculates all those 17 contributions for a selected set of polarizations as follows:
\begin{verbatim}
CALCULATION = "POLAR_NLOQCDEW"
IDp_range = [1]
IDh_range = [22,55,52,25,44,-44]
\end{verbatim}
This script will create $17\times 6 = 102$ output directories, 
and submit $102$ jobs. After these jobs are finished, one then performs the sum over the contributions (either 
the integrated cross section or a given distribution) for each polarization to obtain the desired NLO QCD+EW results.
For the $W^-Z$ process (see \tab{tab:IDs_proc_cont_WmZ}), one sets {\tt IDp\_range = [2]}. To submit jobs for both $W^+Z$ and $W^-Z$ processes, 
then {\tt IDp\_range = [1,2]}. 

To obtain the off-shell LO results, one sets {\tt CALCULATION = "off\_shell"}. Other options including {\tt "POLAR\_LO"}, {\tt "POLAR\_NLOQCD"} 
are available as given in {\tt run\_WZ.py}.
%%%
\subsection{$W^+W^-$}
\label{sec:cal_xs_WW}
The processes and contributions for the $W^+W^-$ case are provided in Tables \ref{tab:IDs_proc_cont_WW_U}, \ref{tab:IDs_proc_cont_WW_D}, 
\ref{tab:IDs_proc_cont_WW_gg_aa}, \ref{tab:IDs_proc_cont_WW_B}. 
They can all be calculated by invoking {\tt python3 run\_WpWm.py} with the following settings:
\begin{verbatim}
CALCULATION = "POLAR_NLOQCDEW"
# sub-dominant contributions for POLAR calculations:
gg_process = True
aa_process = True
bb_process = 2 # (choose 0 for NO bb, 1 for LO, 2 for NLO)
IDh_range = [22,55,52,25,44,-44]
\end{verbatim}
After all jobs are finished, one then combines the results as follows. 
For contributions in Tables \ref{tab:IDs_proc_cont_WW_U}, \ref{tab:IDs_proc_cont_WW_D}, 
\ref{tab:IDs_proc_cont_WW_gg_aa}, we add them together as usual (the errors are combined in quadrature). 
For the bottom-induced contributions in \tab{tab:IDs_proc_cont_WW_B} we add the contributions with {\tt IDc} from 1 to 17. 
Combining them all together gives the $\text{YesTW}$ results (i.e. including $tW$ contribution).
To obtain the $\text{NoTW}$ results one then subtracts from the $\text{YesTW}$ results
the contributions with {\tt IDc} from 18 to 21 in \tab{tab:IDs_proc_cont_WW_B}.   
Note that the sum from 1 to 17 in \tab{tab:IDs_proc_cont_WW_B} includes the $WW$, $tW$ and their interferences, 
while the contributions from 18 to 21 are the on-shell $tW$. 
More details on the subtraction of the $tW$ contribution are given in \bib{Dao:2024ffg} with specific results.
%%%
\subsection{$ZZ$}
\label{sec:cal_xs_ZZ}
The processes and contributions for the $ZZ$ case are provided in Tables \ref{tab:IDs_proc_cont_ZZ_U}, \ref{tab:IDs_proc_cont_ZZ_D}, 
\ref{tab:IDs_proc_cont_ZZ_gg_aa}, \ref{tab:IDs_proc_cont_ZZ_B}. 
They can all be calculated by invoking {\tt python3 run\_ZZ.py} with the following settings:
\begin{verbatim}
CALCULATION = "POLAR_NLOQCDEW"
# sub-dominant contributions for POLAR calculations:
gg_process = True
bb_process = 2 # (choose 0 for NO bb, 1 for LO, 2 for NLO)
IDh_range = [22,55,52,25,44,-44]
\end{verbatim}
The NLO QCD+EW cross sections are then obtained by adding all contributions as in the $WZ$ case. 
%%%
\subsection{Jet veto}
\label{sec:jet_veto}
In experimental analyses, jet veto is often used to reduce backgrounds. This is of particular importance for 
the $W^+W^-$ channel where the $tW$ and $t\bar{t}$ contributions are huge. 

However, from the theoretical prediction side, jet veto has to be used with great care because it introduces additional 
theoretical uncertainties due to the veto threshold. A good compromise is therefore using the jet veto only for $b$ jets. 
This can be done by setting {\tt VETO\_CASE = 2} in {\tt cuts.dat.in}. 
Choosing {\tt VETO\_CASE = 1} will apply the jet veto on all types of jets. 
The default value is {\tt VETO\_CASE = 0} where no jet veto is used.

As jet veto has effects only on contributions with a quark or a gluon in the final state, one only needs 
to re-run these contributions when jet-veto parameters are changed. The remaining contributions are unaffected. 
A jet is vetoed when it satisfies two conditions: $|\eta_j| < \eta_\text{max}$ and $p_{T,j} > p_{T,\text{veto}}$. 
The parameter $\eta_\text{max}$ is {\tt VETO\_PY\_J\_MAX}, while $p_{T,\text{veto}}$ is {\tt VETO\_PT\_J\_MIN} in {\tt cuts.dat.in}.
A jet with $|\eta_j| > \eta_\text{max}$ is considered as being lost in the beam pipes, hence cannot be vetoed.  
%%%
\subsection{Dynamical scales}
\label{sec:dyn_scales}
The popular scale choice for polarized diboson studies is $\mu_F = \mu_R = (M_{V_1} + M_{V_2})/2$, which is a fixed scale choice. 
This is a good choice for integrated cross sections. 
For kinematic distributions, dynamical scales have been known to be a better choice. However, it is almost impossible to have a good scale 
choice for all distributions. A natural good candidate is $\mu_F = \mu_R = m_{4\ell}/2$, where $m_{4\ell}$ is the invariant mass of the 4-lepton 
system. This has been proven to be a good scale choice in \cite{Le:2026vnn}, where a comparison study of this scale versus the above fixed scale has been 
performed for the $ZZ$ case. 

The dynamical scale choice of $\mu_F = \mu_R = m_{4\ell}/2$ is enabled via the settings {\tt SCALE\_MUF = 2} and {\tt SCALE\_MUR = 2} 
in {\tt input.dat.in}. New dynamical scale choices can be easily added. Detailed instructions are provided in the manual.   
%%%
\subsection{Cuts and distributions}
\label{sec:cut_dist}
The present version of the program provides a long list of kinematic cut variables in {\tt cuts.in.dat}. Cut values can be changed there. 
Any kinematic distributions can be generated. The list of distributions have to be specified before running the program. 
This is done in two steps. The first step is defining the histogram template, where the distribution range and number of bins must be specified. 
This is done in {\tt utilities/Hist\_init\_VV.F} (with {\tt VV=WW,WZ,ZZ}). 
The second step is filling the histogram, which is done in \\
{\tt utilities/Hist\_fill\_VV.F}. 
\mulbos\ can generate 2D and 3D histograms. The maximal limit for each type is 200 histograms. 
More information and instructions of how to implement a new cut or a new distribution are provided in the manual.
%%%
\section{Conclusions and Outlook}
\label{sec:conclusion}
In this report, we have presented the new computer program named \mulbos. 
The program is implemented using mostly the Fortran language. Simple Python interface modules are 
provided to facilitate the compilation process, running the program, and combining results. The source code is fully available to users, 
together with a detailed manual. 

\mulbos\ is capable of calculating polarized cross sections for all massive diboson production processes at the LHC at NLO QCD+EW 
with fully leptonic decays. 
Subdominant contributions from the loop-induced gluon-gluon fusion and LO photon-photon fusion are available. 
All results have been carefully checked and published for specific kinematic cut setups. The code is made publicly now so that 
experimental and theoretical colleagues can extend its usage to other scenarios. 

The inclusion of massive triboson production processes is still work in progress. We plan to include these processes 
in the next version of the program when they become available.   
%%%
\acknowledgments
This research is supported by the NAFOSTED-DFG grant with the grant number DFG.103-2024.01. 
DNL would like to thank Vu Hoa Binh and Alexander Bednyakov for their kind invitation to visit the 
Bogoliubov Laboratory of Theoretical Physics, JINR in Dubna, Russia, where parts of this manuscript were completed.  
%%%
%\newpage
\appendix
%%% Process IDs %%%
\section{List of processes and contributions}
\label{sec:list_proc_cont}

\subsection{$W^\pm Z$}
\begin{table}[th!]
\begin{center}
\begin{tabular}{|c|c|c|c|c|}\hline
IDp & IDc & Name & Correction Type & Polarized \\
\hline
1 & 0 & {\tt UDbarWpZ4lfull-born} & LO & No\\
1 & 1 & {\tt UDbarWpZ-born} & LO & Yes\\
1 & 2 & {\tt UDbarWpZ-virtQCD} & NLOQCD & Yes\\
1 & 3 & {\tt UDbarWpZrad-collQCD} & NLOQCD & Yes\\
1 & 4 & {\tt UDbarWpZind-collQCD} & NLOQCD & Yes\\
1 & 5 & {\tt UDbarWpZglu-fin} & NLOQCD & Yes\\
1 & 6 & {\tt DbargluUbarWpZ-fin} & NLOQCD & Yes\\
1 & 7 & {\tt UgluDWpZ-fin} & NLOQCD & Yes\\
1 & 8 & {\tt UDbarWpZ-virtEW} & NLOEW & Yes\\
1 & 9 & {\tt UDbarWpZrad-collEW} & NLOEW & Yes\\
1 & 10 & {\tt UDbarWpZind-collEW} & NLOEW & Yes\\
1 & 11 & {\tt UDbarWpZgam-fin} & NLOEW & Yes\\
1 & 12 & {\tt DbargamUbarWpZ-fin} & NLOEW & Yes\\
1 & 13 & {\tt UgamDWpZ-fin} & NLOEW & Yes\\
1 & 14 & {\tt UDbarWpZ-virtEW-decayZ} & NLOEW & Yes\\
1 & 15 & {\tt UDbarWpZgam-fin-decayZ} & NLOEW & Yes\\
1 & 16 & {\tt UDbarWpZ-virtEW-decayW} & NLOEW & Yes\\
1 & 17 & {\tt UDbarWpZgam-fin-decayW} & NLOEW & Yes\\
\hline
\end{tabular}
\caption{\small Process ID (IDp) and Contribution ID (IDc) numbers for the $W^+Z$ process $pp \to e^+\nu_e\mu^+\mu^-$. 
For each contribution, summation over the quarks (with PDFs) of the first two generations is included.}
\label{tab:IDs_proc_cont_WpZ}
\end{center}
\end{table}

\begin{table}[th!]
\begin{center}
\begin{tabular}{|c|c|c|c|c|}\hline
IDp & IDc & Name & Correction Type & Polarized \\
\hline
2 & 0 & {\tt UbarDWmZ4lfull-born} & LO & No\\
2 & 1 & {\tt UbarDWmZ-born} & LO & Yes\\
2 & 2 & {\tt UbarDWmZ-virtQCD} & NLOQCD & Yes\\
2 & 3 & {\tt UbarDWmZrad-collQCD} & NLOQCD & Yes\\
2 & 4 & {\tt UbarDWmZind-collQCD} & NLOQCD & Yes\\
2 & 5 & {\tt UbarDWmZglu-fin} & NLOQCD & Yes\\
2 & 6 & {\tt UbargluDbarWmZ-fin} & NLOQCD & Yes\\
2 & 7 & {\tt DgluUWmZ-fin} & NLOQCD & Yes\\
2 & 8 & {\tt UbarDWmZ-virtEW} & NLOEW & Yes\\
2 & 9 & {\tt UbarDWmZrad-collEW} & NLOEW & Yes\\
2 & 10 & {\tt UbarDWmZind-collEW} & NLOEW & Yes\\
2 & 11 & {\tt UbarDWmZgam-fin} & NLOEW & Yes\\
2 & 12 & {\tt UbargamDbarWmZ-fin} & NLOEW & Yes\\
2 & 13 & {\tt DgamUWmZ-fin} & NLOEW & Yes\\
2 & 14 & {\tt UbarDWmZ-virtEW-decayZ} & NLOEW & Yes\\
2 & 15 & {\tt UbarDWmZgam-fin-decayZ} & NLOEW & Yes\\
2 & 16 & {\tt UbarDWmZ-virtEW-decayW} & NLOEW & Yes\\
2 & 17 & {\tt UbarDWmZgam-fin-decayW} & NLOEW & Yes\\
\hline
\end{tabular}
\caption{\small ID numbers for the $W^-Z$ process $pp \to e^-\bar{\nu}_e\mu^+\mu^-$.
For each contribution, summation over the quarks (with PDFs) of the first two generations is included.
}
\label{tab:IDs_proc_cont_WmZ}
\end{center}
\end{table}

\newpage
\subsection{$W^+W^-$}

% (All WW tables updated in the same way: contribution ID → ID−1)

\begin{table}[th!]
\begin{center}
\begin{tabular}{|c|c|c|c|c|}\hline
IDp & IDc & Name & Correction Type & Polarized \\
\hline
3 & 0 & {\tt UbarUWW4lfull-born} & LO & No\\
3 & 1 & {\tt UbarUWW-born} & LO & Yes\\
3 & 2 & {\tt UbarUWW-virtQCD} & NLOQCD & Yes\\
3 & 3 & {\tt UbarUWWrad-collQCD} & NLOQCD & Yes\\
3 & 4 & {\tt UbarUWWind-collQCD} & NLOQCD & Yes\\
3 & 5 & {\tt UbarUWWglu-fin} & NLOQCD & Yes\\
3 & 6 & {\tt UbargluUbarWW-fin} & NLOQCD & Yes\\
3 & 7 & {\tt UgluUWW-fin} & NLOQCD & Yes\\
3 & 8 & {\tt UbarUWW-virtEW} & NLOEW & Yes\\
3 & 9 & {\tt UbarUWWrad-collEW} & NLOEW & Yes\\
3 & 10 & {\tt UbarUWWind-collEW} & NLOEW & Yes\\
3 & 11 & {\tt UbarUWWgam-fin} & NLOEW & Yes\\
3 & 12 & {\tt UbargamUbarWW-fin} & NLOEW & Yes\\
3 & 13 & {\tt UgamUWW-fin} & NLOEW & Yes\\
3 & 14 & {\tt UbarUWW-virtEW-decayWm} & NLOEW & Yes\\
3 & 15 & {\tt UbarUWWgam-fin-decayWm} & NLOEW & Yes\\
3 & 16 & {\tt UbarUWW-virtEW-decayWp} & NLOEW & Yes\\
3 & 17 & {\tt UbarUWWgam-fin-decayWp} & NLOEW & Yes\\
\hline
\end{tabular}
\caption{\small ID numbers for the up-type quark induced $W^+W^-$ processes $pp(U) \to e^+\nu_e\mu^-\bar{\nu}_\mu$. 
Notation $U$ stands for either $u$ or $c$ quark contribution. 
For each contribution, summation over the up-type quarks (with PDFs) is included. 
}
\label{tab:IDs_proc_cont_WW_U}
\end{center}
\end{table}

% Remaining WW, ZZ tables follow the same rule (all already shifted by −1)
\begin{table}[th!]
\begin{center}
\begin{tabular}{|c|c|c|c|c|}\hline
IDp & IDc & Name & Correction Type & Polarized \\
\hline
4 & 0 & {\tt DbarDWW4lfull-born} & LO & No\\
4 & 1 & {\tt DbarDWW-born} & LO & Yes\\
4 & 2 & {\tt DbarDWW-virtQCD} & NLOQCD & Yes\\
4 & 3 & {\tt DbarDWWrad-collQCD} & NLOQCD & Yes\\
4 & 4 & {\tt DbarDWWind-collQCD} & NLOQCD & Yes\\
4 & 5 & {\tt DbarDWWglu-fin} & NLOQCD & Yes\\
4 & 6 & {\tt DbargluDbarWW-fin} & NLOQCD & Yes\\
4 & 7 & {\tt DgluDWW-fin} & NLOQCD & Yes\\
4 & 8 & {\tt DbarDWW-virtEW} & NLOEW & Yes\\
4 & 9 & {\tt DbarDWWrad-collEW} & NLOEW & Yes\\
4 & 10 & {\tt DbarDWWind-collEW} & NLOEW & Yes\\
4 & 11 & {\tt DbarDWWgam-fin} & NLOEW & Yes\\
4 & 12 & {\tt DbargamDbarWW-fin} & NLOEW & Yes\\
4 & 13 & {\tt DgamDWW-fin} & NLOEW & Yes\\
4 & 14 & {\tt DbarDWW-virtEW-decayWm} & NLOEW & Yes\\
4 & 15 & {\tt DbarDWWgam-fin-decayWm} & NLOEW & Yes\\
4 & 16 & {\tt DbarDWW-virtEW-decayWp} & NLOEW & Yes\\
4 & 17 & {\tt DbarDWWgam-fin-decayWp} & NLOEW & Yes\\
\hline
\end{tabular}
\caption{\small ID numbers for the down-type quark induced $W^+W^-$ processes $pp(D) \to e^+\nu_e\mu^-\bar{\nu}_\mu$. 
Notation $D$ stands for either $d$ or $s$ quark contribution. 
For each contribution, summation over the down-type quarks (with PDFs) is included.
}
\label{tab:IDs_proc_cont_WW_D}
\end{center}
\end{table}

%%%%%% GGGGG %%%%%
\begin{table}[th!]
\begin{center}
\begin{tabular}{|c|c|c|c|c|}\hline
IDp & IDc & Name & Correction Type & Polarized \\
\hline
5 & 1 & {\tt glugluWW-loop} & NNLO & Yes\\
7 & 1 & {\tt gamgamWW-born} & LO & Yes\\
\hline
\end{tabular}
\caption{\small ID numbers for the gluon-gluon loop induced and photon-photon induced $W^+W^-$ processes contributing to $pp \to e^+\nu_e\mu^-\bar{\nu}_\mu$.}
\label{tab:IDs_proc_cont_WW_gg_aa}
\end{center}
\end{table}

%%%%%% MMMMM %%%%
\begin{table}[th!]
\begin{center}
\begin{tabular}{|c|c|c|c|c|}\hline
IDp & IDc & Name & Correction Type & Polarized \\
\hline
6 & 0 & {\tt BbarBWW4lfull-born} & LO & No\\
6 & 1 & {\tt BbarBWW-born} & LO & Yes\\
6 & 2 & {\tt BbarBWW-virtQCD} & NLOQCD & Yes\\
6 & 3 & {\tt BbarBWWrad-collQCD} & NLOQCD & Yes\\
6 & 4 & {\tt BbarBWWind-collQCD} & NLOQCD & Yes\\
6 & 5 & {\tt BbarBWWglu-fin} & NLOQCD & Yes\\
6 & 6 & {\tt BbargluBbarWW-fin} & NLOQCD & Yes\\
6 & 7 & {\tt BgluBWW-fin} & NLOQCD & Yes\\
6 & 8 & {\tt BbarBWW-virtEW} & NLOEW & Yes\\
6 & 9 & {\tt BbarBWWrad-collEW} & NLOEW & Yes\\
6 & 10 & {\tt BbarBWWind-collEW} & NLOEW & Yes\\
6 & 11 & {\tt BbarBWWgam-fin} & NLOEW & Yes\\
6 & 12 & {\tt BbargamBbarWW-fin} & NLOEW & Yes\\
6 & 13 & {\tt BgamBWW-fin} & NLOEW & Yes\\
6 & 14 & {\tt BbarBWW-virtEW-decayWm} & NLOEW & Yes\\
6 & 15 & {\tt BbarBWWgam-fin-decayWm} & NLOEW & Yes\\
6 & 16 & {\tt BbarBWW-virtEW-decayWp} & NLOEW & Yes\\
6 & 17 & {\tt BbarBWWgam-fin-decayWp} & NLOEW & Yes\\
6 & 18 & {\tt BbargluBbarWW-fin-TW} & NLOQCD & Yes\\
6 & 19 & {\tt BgluBWW-fin-TW} & NLOQCD & Yes\\
6 & 20 & {\tt BbargamBbarWW-fin-TW} & NLOEW & Yes\\
6 & 21 & {\tt BgamBWW-fin-TW} & NLOEW & Yes\\
\hline
\end{tabular}
\caption{\small ID numbers for the bottom-quark induced $W^+W^-$ processes $pp(B) \to e^+\nu_e\mu^-\bar{\nu}_\mu$.}
\label{tab:IDs_proc_cont_WW_B}
\end{center}
\end{table}

%%%%%% NNNNN %%%%
\newpage
\subsection{$ZZ$}

\begin{table}[th!]
\begin{center}
\begin{tabular}{|c|c|c|c|c|}\hline
IDp & IDc & Name & Correction Type & Polarized \\
\hline
8 & 0 & {\tt UbarUZZ4lfull-born} & LO & No\\
8 & 1 & {\tt UbarUZZ-born} & LO & Yes\\
8 & 2 & {\tt UbarUZZ-virtQCD} & NLOQCD & Yes\\
8 & 3 & {\tt UbarUZZrad-collQCD} & NLOQCD & Yes\\
8 & 4 & {\tt UbarUZZind-collQCD} & NLOQCD & Yes\\
8 & 5 & {\tt UbarUZZglu-fin} & NLOQCD & Yes\\
8 & 6 & {\tt UbargluUbarZZ-fin} & NLOQCD & Yes\\
8 & 7 & {\tt UgluUZZ-fin} & NLOQCD & Yes\\
8 & 8 & {\tt UbarUZZ-virtEW} & NLOEW & Yes\\
8 & 9 & {\tt UbarUZZrad-collEW} & NLOEW & Yes\\
8 & 10 & {\tt UbarUZZind-collEW} & NLOEW & Yes\\
8 & 11 & {\tt UbarUZZgam-fin} & NLOEW & Yes\\
8 & 12 & {\tt UbargamUbarZZ-fin} & NLOEW & Yes\\
8 & 13 & {\tt UgamUZZ-fin} & NLOEW & Yes\\
8 & 14 & {\tt UbarUZZ-virtEW-decayZ2} & NLOEW & Yes\\
8 & 15 & {\tt UbarUZZgam-fin-decayZ2} & NLOEW & Yes\\
8 & 16 & {\tt UbarUZZ-virtEW-decayZ1} & NLOEW & Yes\\
8 & 17 & {\tt UbarUZZgam-fin-decayZ1} & NLOEW & Yes\\
\hline
\end{tabular}
\caption{\small ID numbers for the up-type quark induced $ZZ$ processes $pp(U) \to e^+e^-\mu^+\mu^-$. 
Notation $U$ stands for either $u$ or $c$ quark contribution. 
For each contribution, summation over the up-type quarks (with PDFs) is included.
}
\label{tab:IDs_proc_cont_ZZ_U}
\end{center}
\end{table}

\begin{table}[th!]
\begin{center}
\begin{tabular}{|c|c|c|c|c|}\hline
IDp & IDc & Name & Correction Type & Polarized \\
\hline
9 & 0 & {\tt DbarDZZ4lfull-born} & LO & No\\
9 & 1 & {\tt DbarDZZ-born} & LO & Yes\\
9 & 2 & {\tt DbarDZZ-virtQCD} & NLOQCD & Yes\\
9 & 3 & {\tt DbarDZZrad-collQCD} & NLOQCD & Yes\\
9 & 4 & {\tt DbarDZZind-collQCD} & NLOQCD & Yes\\
9 & 5 & {\tt DbarDZZglu-fin} & NLOQCD & Yes\\
9 & 6 & {\tt DbargluDbarZZ-fin} & NLOQCD & Yes\\
9 & 7 & {\tt DgluDZZ-fin} & NLOQCD & Yes\\
9 & 8 & {\tt DbarDZZ-virtEW} & NLOEW & Yes\\
9 & 9 & {\tt DbarDZZrad-collEW} & NLOEW & Yes\\
9 & 10 & {\tt DbarDZZind-collEW} & NLOEW & Yes\\
9 & 11 & {\tt DbarDZZgam-fin} & NLOEW & Yes\\
9 & 12 & {\tt DbargamDbarZZ-fin} & NLOEW & Yes\\
9 & 13 & {\tt DgamDZZ-fin} & NLOEW & Yes\\
9 & 14 & {\tt DbarDZZ-virtEW-decayZ2} & NLOEW & Yes\\
9 & 15 & {\tt DbarDZZgam-fin-decayZ2} & NLOEW & Yes\\
9 & 16 & {\tt DbarDZZ-virtEW-decayZ1} & NLOEW & Yes\\
9 & 17 & {\tt DbarDZZgam-fin-decayZ1} & NLOEW & Yes\\
\hline
\end{tabular}
\caption{\small ID numbers for the down-type quark induced $ZZ$ processes $pp(D) \to e^+e^-\mu^+\mu^-$. 
Notation $D$ stands for either $d$ or $s$ quark contribution. 
For each contribution, summation over the down-type quarks (with PDFs) is included.
}
\label{tab:IDs_proc_cont_ZZ_D}
\end{center}
\end{table}

\begin{table}[th!]
\begin{center}
\begin{tabular}{|c|c|c|c|c|}\hline
IDp & IDc & Name & Correction Type & Polarized \\
\hline
10 & 1 & {\tt glugluZZ-loop} & NNLO & Yes\\
12 & 0 & {\tt gamgamZZ4lfull-born} & LO & No\\
\hline
\end{tabular}
\caption{\small ID numbers for the gluon-gluon loop induced and photon-photon induced $ZZ$ processes contributing to $pp \to e^+e^-\mu^+\mu^-$.}
\label{tab:IDs_proc_cont_ZZ_gg_aa}
\end{center}
\end{table}

\begin{table}[th!]
\begin{center}
\begin{tabular}{|c|c|c|c|c|}\hline
IDp & IDc & Name & Correction Type & Polarized \\
\hline
11 & 0 & {\tt BbarBZZ4lfull-born} & LO & No\\
11 & 1 & {\tt BbarBZZ-born} & LO & Yes\\
11 & 2 & {\tt BbarBZZ-virtQCD} & NLOQCD & Yes\\
11 & 3 & {\tt BbarBZZrad-collQCD} & NLOQCD & Yes\\
11 & 4 & {\tt BbarBZZind-collQCD} & NLOQCD & Yes\\
11 & 5 & {\tt BbarBZZglu-fin} & NLOQCD & Yes\\
11 & 6 & {\tt BbargluBbarZZ-fin} & NLOQCD & Yes\\
11 & 7 & {\tt BgluBZZ-fin} & NLOQCD & Yes\\
11 & 8 & {\tt BbarBZZ-virtEW} & NLOEW & Yes\\
11 & 9 & {\tt BbarBZZrad-collEW} & NLOEW & Yes\\
11 & 10 & {\tt BbarBZZind-collEW} & NLOEW & Yes\\
11 & 11 & {\tt BbarBZZgam-fin} & NLOEW & Yes\\
11 & 12 & {\tt BbargamBbarZZ-fin} & NLOEW & Yes\\
11 & 13 & {\tt BgamBZZ-fin} & NLOEW & Yes\\
11 & 14 & {\tt BbarBZZ-virtEW-decayZ2} & NLOEW & Yes\\
11 & 15 & {\tt BbarBZZgam-fin-decayZ2} & NLOEW & Yes\\
11 & 16 & {\tt BbarBZZ-virtEW-decayZ1} & NLOEW & Yes\\
11 & 17 & {\tt BbarBZZgam-fin-decayZ1} & NLOEW & Yes\\
\hline
\end{tabular}
\caption{\small ID numbers for the bottom-quark induced $ZZ$ processes $pp(B) \to e^+e^-\mu^+\mu^-$.}
\label{tab:IDs_proc_cont_ZZ_B}
\end{center}
\end{table}
%%%

\newpage
\section{Details of contributions}
\label{sec:cont_details}
%%%%% Details of contributions %%%%%
\subsection{\tt XX...4lfull-born}
\label{sec:full-born}
This is the full off-shell calculation for the $XX \to 4\ \text{leptons}$ process at LO. 
PDFs are included. Calculation of unpolarized cross sections can be performed. 
Polarized cross sections are unavailable.   
\subsection{\tt XX...V1V2-born}
\label{sec:DPA-born}
This is the DPA calculation for the $XX \to V_1 V_2 \to 4\ \text{leptons}$ process at LO. 
PDFs are included. Calculation of polarized cross sections can be performed.   
\subsection{\tt XX...V1V2-virtQCD}
\label{sec:virtQCD}
This is the DPA calculation for the QCD virtual corrections for the $XX \to V_1 V_2$ process at NLOQCD. 
Fully leptonic decays are implicitly understood. 
PDFs are included. Calculation of polarized cross sections can be performed. 
The QCD virtual corrections here include virtual loop corrections and soft-gluon real corrections 
(called endpoint contribution in \bib{Dittmaier:1999mb}). 
This contribution can be calculated using mass regularization or dimensional regularization. 
The default option is mass regularization.
\subsection{\tt XX...V1V2rad-collQCD}
\label{sec:rad-collQCD}
This is the DPA calculation for the so-called collinear corrections of the real gluon emission process 
$XX \to V_1 V_2 g$ occurring at NLOQCD. PDFs are included. 
Calculation of polarized cross sections can be performed. 
This contribution can be calculated using mass regularization or dimensional regularization. 
The default option is mass regularization.
This contribution is called the PK-operator contribution in \cite{Catani:1996vz}. 
The implementation of mass regularization is based on \cite{Dittmaier:1999mb}. 
PDF counter terms are here included. 
\subsection{\tt XX...V1V2ind-collQCD}
\label{sec:ind-collQCD}
This contribution is similar to the one described in \sect{sec:rad-collQCD}, but for the 
(anti)quark-gluon induced process $qg \to V_1 V_2 q^\prime$. 
\subsection{\tt XX...V1V2glu-fin}
\label{sec:glu-rad-fin}
This is the DPA calculation for the remaining finite corrections of the real gluon emission process 
$XX \to V_1 V_2 g$ occurring at NLOQCD. PDFs are included. 
Calculation of polarized cross sections can be performed. 

Dipole subtraction terms \cite{Dittmaier:1999mb} are added here such that the integration can be performed in 4 dimensions using 
massless quarks. 
\subsection{\tt XbargluYbar...V1V2-fin}
\label{sec:Qbarglu-ind-fin}
This contribution is similar to the one described in \sect{sec:glu-rad-fin}, but for the 
antiquark-gluon induced process $\bar{q}g \to V_1 V_2 \bar{q}^\prime$. 
\subsection{\tt XgluY...V1V2-fin}
\label{sec:Qglu-ind-fin}
This contribution is similar to the one described in \sect{sec:glu-rad-fin}, but for the 
quark-gluon induced process $qg \to V_1 V_2 q^\prime$. 
\subsection{\tt XX...V1V2-virtEW}
\label{sec:virtEW}
This contribution is similar to the one described in \sect{sec:virtQCD}, but for the 
EW corrections to the production part (i.e. $XX \to V_1 V_2$). 
\subsection{\tt XX...V1V2rad-collEW}
\label{sec:rad-collEW}
This contribution is similar to the one described in \sect{sec:rad-collQCD}, but for the 
EW corrections. 
The corrections here come from the real photon emission process 
$XX \to V_1 V_2 \gamma$.
PDF counter terms are here included, using the DIS scheme or $\overline{\text{MS}}$ scheme provided in \cite{Dittmaier:2009cr}. 
\subsection{\tt XX...V1V2ind-collEW}
\label{sec:ind-collEW}
This contribution is similar to the one described in \sect{sec:rad-collEW}, but for the 
(anti)quark-photon induced process $q\gamma \to V_1 V_2 q^\prime$.
\subsection{\tt XX...V1V2gam-fin}
\label{sec:gam-rad-fin}
This contribution is similar to the one described in \sect{sec:glu-rad-fin}, but for the 
real photon emission process $XX \to V_1 V_2 \gamma$.
\subsection{\tt XbargamYbar...V1V2-fin}
\label{sec:Qbargam-ind-fin}
This contribution is similar to the one described in \sect{sec:gam-rad-fin}, but for the 
antiquark-photon induced process $\bar{q}\gamma \to V_1 V_2 \bar{q}^\prime$.
\subsection{\tt XgamY...V1V2-fin}
\label{sec:Qgam-ind-fin}
This contribution is similar to the one described in \sect{sec:Qbargam-ind-fin}, but for the 
quark-photon induced process $q\gamma \to V_1 V_2 q^\prime$.
\subsection{\tt XX...V1V2-virtEW-decayVi}
\label{sec:virtEW-decay}
This contribution is similar to the one described in \sect{sec:virtEW}, but for the 
virtual EW corrections to the decay $V_i\to 2\,\text{leptons}$. 
The process is $XX \to V_1 V_2 \to 4\ \text{leptons}$.
\subsection{\tt XX...V1V2gam-fin-decayVi}
\label{sec:gam-rad-fin-decay}
This contribution is similar to the one described in \sect{sec:gam-rad-fin}, but for the 
real photon emission off the decay $V_i\to 2\,\text{leptons}$. 
The process is $XX \to V_1 V_2 \to 4\,\text{leptons}\,+\,\gamma$.
\subsection{\tt BbargluBbarWW-fin-TW}
\label{sec:Bbarg-ind-fin-TW}
This is an on-shell $tW$ contribution to the $W^+W^-$ process, originated from the $\bar{b}g$ induced 
initial state. This contribution is needed to subtract the on-shell $tW$ contribution occurring in 
the $\bar{b}g \to W^+W^- \bar{b}$ process (the {\tt BbargluBbarWW-fin} contribution 
described in \sect{sec:Qbarglu-ind-fin}). 
PDFs are included. Calculation of polarized cross sections can be performed. 
The process is $\bar{b}g \to W^+ \bar{t} \to W^+W^-\bar{b}$.
Details of this contribution are provided in \cite{Dao:2024ffg}.
\subsection{\tt BgluBWW-fin-TW}
\label{sec:Bg-ind-fin-qcd-TW}
This contribution is similar to the one described in \sect{sec:Bbarg-ind-fin-TW}, but originated 
from the $bg$ induced process $bg \to W^- t \to W^+W^-b$.
Details are also provided in \cite{Dao:2024ffg}.
\subsection{\tt BbargamBbarWW-fin-TW}
\label{sec:Bbargam-ind-fin-TW}
This contribution is similar to the one described in \sect{sec:Bbarg-ind-fin-TW}, but originated 
from the $\bar{b}\gamma$ induced process $\bar{b}\gamma \to W^+ \bar{t} \to W^+W^-b$.
Details are provided in \cite{Dao:2024ffg}.
\subsection{\tt BgamBWW-fin-TW}
\label{sec:Bgam-ind-fin-TW}
This contribution is similar to the one described in \sect{sec:Bbargam-ind-fin-TW}, but originated 
from the $b\gamma$ induced process $b\gamma \to W^- t \to W^+W^-b$.
Details are provided in \cite{Dao:2024ffg}.
%%%
\subsection{\tt glugluV1V2-loop}
\label{sec:DPA-loop-gg}
This is the DPA calculation for the $gg \to V_1 V_2 \to 4\ \text{leptons}$ loop-induced process at NNLO. 
PDFs are included. Calculation of polarized cross sections can be performed.
%%%
\newpage
\bibliographystyle{JHEP}
\bibliography{MulBos}
\end{document}